\documentclass[preprint,12pt,authoryear]{elsarticle}

\usepackage{amssymb}
\usepackage{amsmath}
\usepackage{array}
\usepackage{tabularx}
\newcolumntype{Y}{>{\raggedright\arraybackslash}X}
\usepackage{url}
\usepackage{booktabs}
\usepackage{multirow}
\usepackage{pifont}
\newcommand{\cmark}{\ding{51}}
\newcommand{\xmark}{\ding{55}}
\usepackage{caption}
\usepackage{float}
\usepackage[section]{placeins}
\journal{arXiv}
\begin{document}

\begin{frontmatter}

\title{ReFract: Projection-aware diffusion model with Radon-domain
attention for noise-robust electron backscatter diffraction pattern restoration and crystallographic indexing}

\author[kims,ust,fn1]{Hoang Hai Nam Nguyen}
\author[kims,fn1]{Chihun Lee}
\author[kims,ust]{Jaimyun Jung}
\author[kims]{Eun Young Kim}
\author[kims]{Kyung Song}
\author[kims]{Sang-Won Lee}
\author[kims]{Seong-Hoon Kang}
\author[kims,ust]{Ho Won Lee\corref{cor1}}
\cortext[cor1]{Corresponding author. Korea Institute of Materials Science, 797 Changwon-daero, Seongsan-gu, Changwon-si, Gyeongsangnam-do 51508, Republic of Korea. Tel.: +82-55-280-3843.}
\fntext[fn1]{These authors contributed equally to this work.}
\ead{h.lee@kims.re.kr}

\affiliation[kims]{organization={Korea Institute of Materials Science}, addressline={797 Changwon-daero, Seongsan-gu}, city={Changwon-si, Gyeongsangnam-do}, postcode={51508}, country={Republic of Korea}}
\affiliation[ust]{organization={University of Science and Technology}, addressline={217 Gajeong-ro, Yuseong-gu}, city={Daejeon}, postcode={34113}, country={Republic of Korea}}

\begin{abstract}
Electron backscatter diffraction (EBSD) is a widely used technique for measuring the crystal orientation and microstructure of crystalline materials, recording a diffraction image, the Kikuchi pattern, at every scan point. Under insufficient beam current, short exposure time, or elevated camera gain, noise obscures the Kikuchi bands and degrades indexing, the step that assigns an orientation from band geometry. Restoration must therefore preserve band geometry, not pixel fidelity alone, because indexers read that geometry in the Hough or Radon domain, where each line-like band becomes a single localized peak. This study proposes Radon-enhanced feature refinement with attention in cross-domain transform (ReFract), a conditional diffusion framework that couples image-space denoising with Radon-domain structural priors through an attention module. Pure nickel and Ti-6Al-4V alloy EBSD datasets were evaluated under both in-distribution and out-of-distribution acquisition conditions against convolutional, transformer, and diffusion baselines. ReFract achieves competitive peak signal-to-noise ratio (PSNR) and structural similarity (SSIM), and the most favorable downstream indexing metrics for both materials. On the out-of-distribution Ti-6Al-4V scan, it raises the indexing success rate from 73.4\% for the defective input to 96.1\% and reduces the mean misorientation from 33.6 to 1.10 degrees. The best baseline reaches 94.9\% and 1.76 degrees. Qualitatively, it yields cleaner Kikuchi bands and better-preserved band intersections, and the resulting inverse pole figure orientation maps are more spatially coherent. These results indicate that projection-guided diffusion improves EBSD restoration when downstream crystallographic fidelity matters as much as visual quality.
\end{abstract}


\end{frontmatter}

\section{Introduction}

Electron backscatter diffraction (EBSD) is a scanning electron microscopy technique that maps the crystallographic orientation, phase, grain boundaries, and deformation state of a sample at each scan point \citep{ref1}. The method has been widely adopted for the quantitative characterization of grain and sub-grain structures in crystalline materials  \citep{ref39, ref-schwartz}, and now also underpins key applications such as strain mapping and three-dimensional microstructural reconstruction \citep{ref40}. At each scan point, an EBSD pattern is recorded that contains sets of bright parallel lines, called Kikuchi bands, whose positions, widths, and intersection angles encode the local crystal orientation. The indexing software locates these bands by mapping the pattern into the Hough \citep{ref29} or Radon \citep{ref28} domain, where each line-like band becomes a single localized peak that is easy to detect. The detected band geometry is then matched against a reference library to assign an orientation \citep{ref2}. Because the orientation read out by this pipeline is only as reliable as the bands it can detect, pattern noise remains a major limiting factor in accurate EBSD analysis.

Existing approaches tackle noisy patterns either at the indexing stage or at the pattern stage. Whole-pattern matching and pattern averaging make indexing more tolerant of noise, whereas learned denoisers, most recently diffusion models, restore the patterns themselves before indexing (Section~\ref{sec:related}). These restoration models, however, treat EBSD patterns as generic two-dimensional images: they are trained and evaluated in pixel space, whereas the indexer reads the patterns in the Radon domain. As a result, a restoration can look clean in pixel space while still shifting or blurring the bands that the indexer relies on.

In this study, we propose Radon-enhanced feature refinement with attention in cross-domain transform (ReFract), a conditional diffusion framework for EBSD pattern restoration that incorporates Radon-domain processing into the network through an attention module. At the core of the model is a Radon-domain self-attention (RSA) block. It rotates and projects intermediate feature maps at a set of learnable angles to generate a sinogram, applies multi-head self-attention along the angular and radial axes, sharpens the representation with a ramp filter, and back-projects it into image space. This design enables the network to reason about Kikuchi band geometry in the same Radon representation \citep{ref28} employed by classical Hough-based indexing methods \citep{ref2}. A projection consistency objective complements the standard denoising loss by minimizing the distance between the Radon transforms of the predicted and clean patterns, thereby enforcing agreement in both projection and image spaces. We evaluate the model on two datasets: the publicly available EBSD\_Ni collection of pure nickel patterns \citep{ref7} and an EBSD\_Ti64ELI dataset of the Ti-6Al-4V extra-low interstitial (ELI) alloy acquired for this study. The restored patterns are then re-indexed with the PyEBSDIndex pipeline~\citep{ref6}, which is described in~\ref{appendix:radon_indexing}. On both datasets, ReFract achieves the lowest mean misorientation and the highest indexing success rate among the tested CascadedGaze~\citep{ref13}, Restormer~\citep{ref14}, and denoising diffusion probabilistic model (DDPM)~\citep{ref15} baselines, while also attaining competitive image fidelity under in-distribution and out-of-distribution acquisition conditions.

The remainder of this paper is organized as follows. Section~\ref{sec:related} reviews related work, Section~\ref{sec:method} describes ReFract, Section~\ref{sec:setup} describes the datasets and evaluation protocol, Section~\ref{sec:results} presents and discusses the results, and Section~\ref{sec:conclusions} concludes the paper.

\section{Related work}
\label{sec:related}

\subsection{Hough-based indexing and its alternatives}
Despite the widespread use of Hough-based indexing, the pipeline has inherent limitations. It extracts only band positions and intersection angles, discarding relative band intensities and fine features near the zone axis. Consequently, template-matching methods that exploit these features can match or surpass the precision of Hough-based indexing \citep{ref42}, whereas conventional Hough-based methods remain susceptible to high-confidence misindexing of pseudo-symmetric phases \citep{ref43} and exhibit an angular error floor of approximately $0.5^{\circ}$, even for high-quality patterns \citep{ref44,ref46}. Therefore, subsequent work branched in two directions. The first replaced band detection with whole-pattern matching, in which dictionary indexing matches each measurement against a dense library of simulated patterns, improving accuracy on noisy inputs at high computational cost \citep{ref5}, while a later spherical-harmonic formulation recovered comparable robustness an order of magnitude faster \citep{ref45}. The second kept using Hough indexing but improved its input. Non-local pattern averaging and re-indexing denoises each pattern from its neighbors before indexing \citep{ref46}, and PyEBSDIndex consolidates these ideas in a GPU-accelerated Radon indexer delivering sub-degree accuracy at high throughput \citep{ref6}. However, all of these methods still treat band geometry as the primary unit of information, and none of them brings projection-domain structure into pattern restoration.

\subsection{Learned priors for EBSD and scientific imaging}
Learned image priors, and in particular denoising diffusion models \citep{ref15}, are now standard in computer vision and increasingly used in scientific imaging \citep{ref47}. Examples include convolutional neural networks (CNNs) that detect anomalies in X-ray diffraction images to flag sub-optimal data collection \citep{czyzewski2021xrd}, and cold diffusion models for low-dose computed tomography (CT) denoising \citep{zhang2025colddiff}. In EBSD, where machine learning is now applied across the characterization workflow \citep{ref48}, including crystallographically consistent inpainting of corrupted EBSD maps with adversarial and graph neural networks \citep{zheng2026ebsd}, this development has followed the same two directions. The first replaces indexing with a learned mapping. A CNN trained on simulated nickel patterns matches dictionary-indexing accuracy at a fraction of the inference cost \citep{ref49}, later extended to experimental patterns with a reliability metric for label-free confidence \citep{ref50} and broadened to identify crystal point and space groups directly from a single pattern \citep{ref51}. Because these networks read the raw measurement, however, severely degraded patterns still cause indexing failure. The second direction therefore restores the patterns before indexing. A denoising autoencoder for Kikuchi patterns, trained on EMsoft-simulated data \citep{ref-emsoft}, recovered band contrast in low-dose measurements and improved indexing confidence and image quality \citep{ref8}, and a conditional generative adversarial network (GAN) recast denoising as image-to-image translation, generalizing across face-centered cubic, body-centered cubic, and hexagonal close-packed alloys \citep{ref9}.

\subsection{Diffusion models and transform-domain restoration}
The pixel-domain restoration models above perform a single-pass regression or adversarial mapping and provide no built-in mechanism for expressing uncertainty or incorporating the underlying physics that generates the pattern. Recent studies have therefore introduced diffusion models to the same problem. The first study paired a two-stage U-Net diffusion denoiser with an auxiliary regression head that predicts pattern quality and drives an adaptive feedback loop. This loop adapts the denoising schedule per sample and flags cases in which no meaningful Kikuchi signal remains \citep{ref17}. A second study compared DDPM, denoising diffusion implicit model (DDIM), and latent diffusion variants on short-exposure Kikuchi patterns, reporting that diffusion priors recover weak bands and poles lost at reduced exposure \citep{ref-prajapat}. In all of these studies, EBSD patterns are still treated as generic two-dimensional image data, leaving the projection-domain structure exploited by Hough- and Radon-based indexers outside the network architecture itself. Other restoration problems already exploit transform-domain structure: dual-domain networks for sparse-view CT reconstruction process both the sinogram and the image \citep{deng2025coodudo}, and conditional diffusion for image restoration has been strengthened by fusing frequency-domain and spatial features \citep{xie2025reffusion}. In EBSD, by contrast, learned restoration methods remain unable to explicitly enforce the line-projection geometry that defines a physically valid Kikuchi pattern. ReFract addresses this gap by bringing the Radon transform used by the indexer into the restoration network itself, both as an attention mechanism and as a training loss.

\section{Method}
\label{sec:method}

\subsection{Problem formulation}
\begin{figure}[!htbp]
\centering
\includegraphics[width=\textwidth]{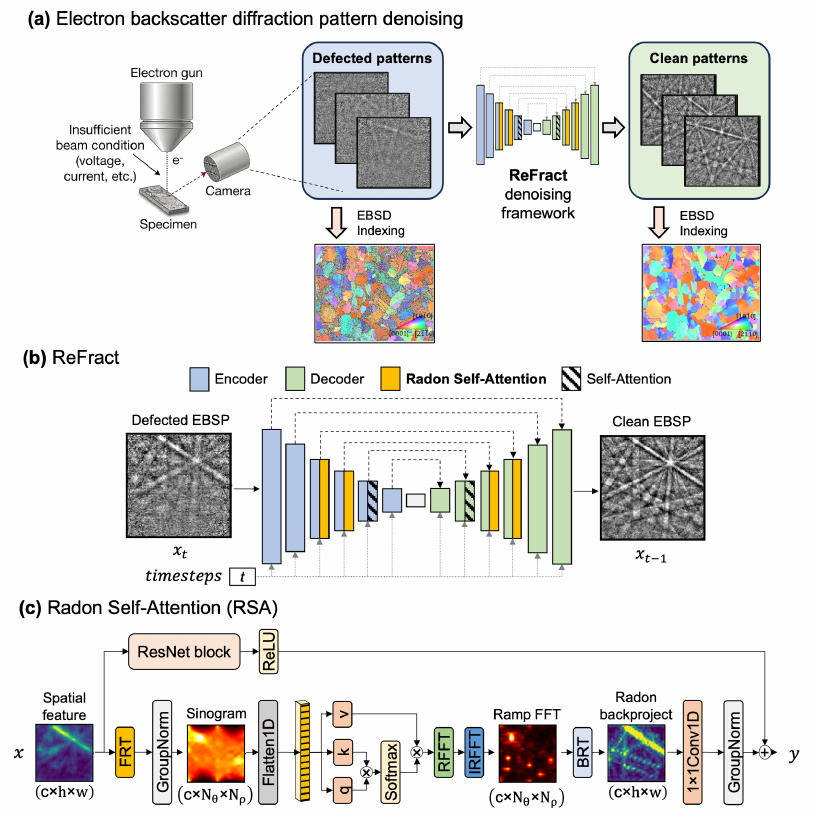}
\caption{Overview of the proposed ReFract framework. (a)~Motivation: defective EBSD acquisition produces noisy patterns and unreliable orientation maps. (b)~Conditional diffusion U-Net with RSA blocks at the encoder/decoder stages and self-attention at the bottleneck. (c)~RSA module: features are projected into a sinogram (FRT), attended in the transform domain, ramp-filtered (RFFT/IRFFT), and back-projected to image space through a gated residual.}
\label{fig:refract_framework_overview}
\end{figure}

Let $c \in \mathbb{R}^{H \times W}$ denote a defective EBSD pattern and let $x_0 \in \mathbb{R}^{H \times W}$ denote its clean counterpart available during training. The goal is to learn a conditional restoration model that recovers a clean estimate $\hat{x}_0$ from $c$ while preserving Kikuchi band geometry for reliable downstream indexing. Standard pixel-wise objectives, such as mean squared error, assign equal weight to all spatial locations and impose no explicit penalty on distortions of the oriented line structures that encode crystallographic information. Consequently, a model trained with such objectives alone may produce visually plausible restorations while subtly displacing band positions, altering intersection angles, or changing radial spacings, all of which can propagate directly into orientation errors. ReFract therefore couples a conditional diffusion backbone with Radon-domain structural priors that explicitly regularize the geometry of Kikuchi bands in both training and inference; Figure~\ref{fig:refract_framework_overview} gives an overview.

\subsection{Radon-domain self-attention}

The forward Radon transform (FRT) maps a two-dimensional signal into a sinogram by integrating image intensity along lines parameterized by projection angle \(\theta\) and radial offset \(\rho\) \citep{ref28,ref29}:
\begin{equation}
R_{\theta}(\rho) = \int f\!\left(\rho\cos\theta - s\sin\theta,\; \rho\sin\theta + s\cos\theta\right)\, ds.
\label{eq:radon_continuous}
\end{equation}
In the proposed module, intermediate feature maps \(\mathbf{X} \in \mathbb{R}^{B \times C \times H \times W}\) are projected into the Radon domain using \(N_{\theta}=32\) learnable angles \(\{\theta_k\}_{k=1}^{N_\theta}\). For each angle, the feature map is rotated and averaged along the column direction:
\begin{equation}
\mathbf{S}_{b,j}(\theta_k,\rho)
=
\frac{1}{W}
\sum_{s=1}^{W}
\mathbf{X}^{\mathrm{rot}}_{b,j}(\rho,s;\theta_k),
\label{eq:radon_attention}
\end{equation}
where $b$ and $j$ index the sample in the batch and the feature channel, and $\mathbf{X}^{\mathrm{rot}}_{b,j}(\cdot\,;\theta_k)$ is the corresponding feature map rotated by $\theta_k$. This yields a sinogram \(\mathbf{S} \in \mathbb{R}^{B \times C \times N_{\theta} \times H}\). In this representation, extended line structures such as Kikuchi bands are converted into localized responses, making global band relationships easier to model. We therefore flatten the \(N_{\theta} \times H\) angular-radial coordinates into a token sequence and apply multi-head self-attention through learned query, key, and value projections.

Let \(\mathbf{S}'\) denote the attended sinogram features. Before mapping them back to the spatial domain, we apply a ramp filter along the radial axis to compensate for the low-frequency bias of plain back-projection:
\begin{equation}
\mathbf{S}'_{\mathrm{filtered}}
=
\mathcal{F}^{-1}
\left(
|\omega| \cdot \mathcal{F}[\mathbf{S}']
\right),
\label{eq:ramp_filter}
\end{equation}
where \(\mathcal{F}\) and \(\mathcal{F}^{-1}\) denote the real-valued fast Fourier transform (RFFT) and its inverse (IRFFT) applied along the radial axis. The filtered sinogram is then back-projected by inverse rotation and averaging across angles, followed by an output projection and a position-wise multilayer perceptron. Finally, the result is fused with the input through a gated residual connection:
\begin{equation}
\mathbf{Y}
=
\mathbf{X}
+
\gamma \cdot
\mathrm{MLP}
\Bigl(
\mathrm{BackProj}
(
\mathbf{S}'_{\mathrm{filtered}}
)
\Bigr),
\label{eq:radon_residual}
\end{equation}
where \(\gamma\) is a learnable scalar initialized to \(0.01\). Since the projection angles are learnable, the module can adaptively discover the directions that best capture Kikuchi band geometry, thereby promoting band continuity and suppressing spatially inconsistent noise.

\begin{figure}[!htbp]
\centering
\includegraphics[width=\textwidth]{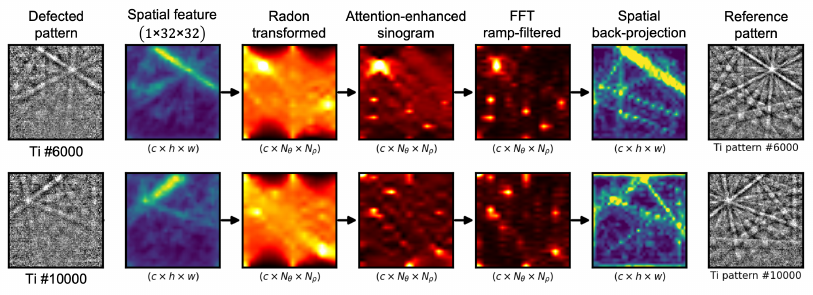}
\caption{Step-by-step visualization of the RSA module for two representative EBSD patterns. Each row shows intermediate outputs through six processing stages: spatial feature map~$(c{\times}h{\times}w)$, sinogram after the forward Radon transform~$(c{\times}N_\theta{\times}N_\rho)$, attention-enhanced sinogram, ramp-filtered frequency representation~$(c{\times}N_\theta{\times}N_\rho/2{+}1)$, sinogram back-projected to spatial domain, and final spatial feature after full back-projection with ramp filtering~$(c{\times}h{\times}w)$. The rightmost column shows the corresponding clean reference pattern~(GT) for comparison.}
\label{fig:radon_demo}
\end{figure}

Figure~\ref{fig:radon_demo} shows these operations on intermediate U-Net features for two representative patterns. The reconstructed feature map returns to the spatial domain with amplified Kikuchi bands, cleaner line continuity, and clearer local detail than the original U-Net features alone.

\subsection{Training objective and inference}

For training, the forward diffusion process \citep{ref15} generates
\begin{equation}
x_t = \sqrt{\bar{\alpha}_t}\,x_0 + \sqrt{1-\bar{\alpha}_t}\,\epsilon,
\qquad \epsilon\sim\mathcal{N}(0,I),
\label{eq:forward_diffusion}
\end{equation}
and the conditional noise-prediction network estimates
\begin{equation}
\hat{\epsilon} = \epsilon_\theta([c, x_t], t).
\label{eq:eps_pred_train}
\end{equation}
The diffusion loss is the mean squared error between the predicted and injected noise:
\begin{equation}
\mathcal{L}_{\mathrm{diff}} = \|\hat{\epsilon} - \epsilon\|_2^2,
\label{eq:diff_loss}
\end{equation}
and the predicted clean image is recovered as
\begin{equation}
\hat{x}_0
=
\frac{x_t-\sqrt{1-\bar{\alpha}_t}\,\hat{\epsilon}}
{\sqrt{\bar{\alpha}_t}}.
\label{eq:x0_recon_train}
\end{equation}

To impose physics-informed supervision during training \citep{ref31}, we introduce a Radon-domain loss that compares the sinograms of the predicted clean image $\hat{x}_0$ and the ground-truth clean image $x_0$. Both images are first normalized to the range $[0,1]$ and passed through a fixed differentiable Radon transform using $N_{\theta}=90$ uniformly spaced projection angles over $[0,\pi)$. In contrast to the learnable Radon projection used in the attention module, the angles in the loss branch are fixed to provide stable and dense angular sampling consistent with EBSD indexing practice. We define the differentiable Radon transform as
\begin{equation}
\mathcal{R}(x)[i,r]
=
\sum_{\rho} W[r,\rho]\;
\frac{\sum_{u}\big(\mathrm{Rot}_{\theta_i}(x)\big)(\rho,u)\,\big(\mathrm{Rot}_{\theta_i}(m)\big)(\rho,u)}
{\sum_{u}\big(\mathrm{Rot}_{\theta_i}(m)\big)(\rho,u) + \varepsilon},
\label{eq:radon_impl}
\end{equation}
where $m$ is an all-ones image whose rotated copy counts the pattern pixels on each projection line, so that each projection is a line mean, $W[r,\rho]$ denotes soft radial binning weights, and $\varepsilon$ is a small stability constant. The rotation operator is implemented by differentiable bilinear sampling \citep{ref30}. The Radon loss is then defined as the mean absolute difference between the two sinograms:
\begin{equation}
\mathcal{L}_{\mathrm{rad}}
=
\frac{1}{C N_{\theta} H}
\sum
\left|
\mathcal{R}(\hat{x}_0)
-
\mathcal{R}(x_0)
\right|,
\label{eq:rad_loss}
\end{equation}
which explicitly encourages preservation of global line geometry and band localization in a way that pixel-wise losses alone do not.

The final training objective is
\begin{equation}
\mathcal{L}
=
\mathcal{L}_{\mathrm{diff}}
+
\lambda_{\mathrm{rad}}\,\mathcal{L}_{\mathrm{rad}},
\label{eq:total_loss}
\end{equation}
where $\lambda_{\mathrm{rad}}$ balances the auxiliary Radon-domain supervision and is set per dataset.

At inference the clean pattern is unavailable, so the reverse process starts from pure noise, $x_T\sim\mathcal{N}(0,I)$, and follows the deterministic DDIM trajectory \citep{ref27}. At each step $\hat{\epsilon}_k = \epsilon_\theta([c,x_{t_k}],t_k)$ is predicted with $c$ concatenated to the latent, $\hat{x}_{0,k}$ is recovered using Eq.~\eqref{eq:x0_recon_train}, and the latent is advanced as
\begin{equation}
x_{t_{k-1}}
=
\sqrt{\bar{\alpha}_{t_{k-1}}}\,\hat{x}_{0,k}
+
\sqrt{1-\bar{\alpha}_{t_{k-1}}}\,\hat{\epsilon}_k .
\label{eq:ddim_update}
\end{equation}
Inference is thus standard conditional DDIM, in which the projection-domain prior enters at inference only through the RSA blocks inside $\epsilon_\theta$, whereas $\mathcal{L}_{\mathrm{rad}}$ is applied during training alone.

\section{Experimental setup}
\label{sec:setup}
\subsection{Datasets and benchmarking protocol}

\begin{figure}[!ht]
\centering
\includegraphics[width=\textwidth]{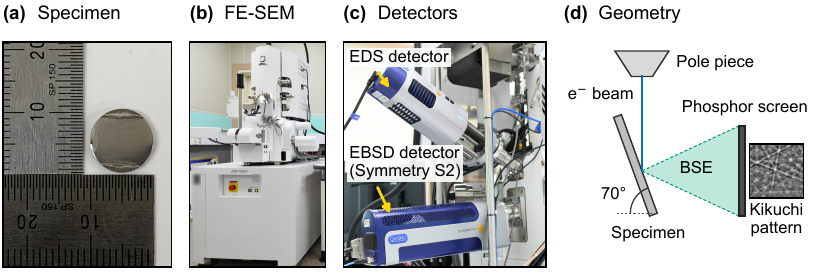}
\caption{Experimental setup for the EBSD\_Ti64ELI dataset. (a)~Electropolished Ti-6Al-4V ELI specimen beside a millimeter rule. (b)~Field-emission SEM (JEOL JSM-7900F); an equipment label on the base is masked for anonymous review. (c)~Oxford Instruments Symmetry S2 EBSD detector and an energy-dispersive X-ray spectroscopy (EDS) detector mounted on the SEM chamber. (d)~Schematic of the acquisition geometry (not to scale): the specimen is tilted by $70^{\circ}$ toward the phosphor screen, and backscattered electrons (BSE) form the Kikuchi pattern on the screen (shown: a clean-reference pattern from Scan~1).}
\label{fig:setup}
\end{figure}

Two EBSD datasets are used: the publicly available EBSD\_Ni dataset and the EBSD\_Ti64ELI dataset acquired for this study with the setup shown in Figure~\ref{fig:setup}.

\begin{figure}[!ht]
\centering
\includegraphics[width=0.90\textwidth]{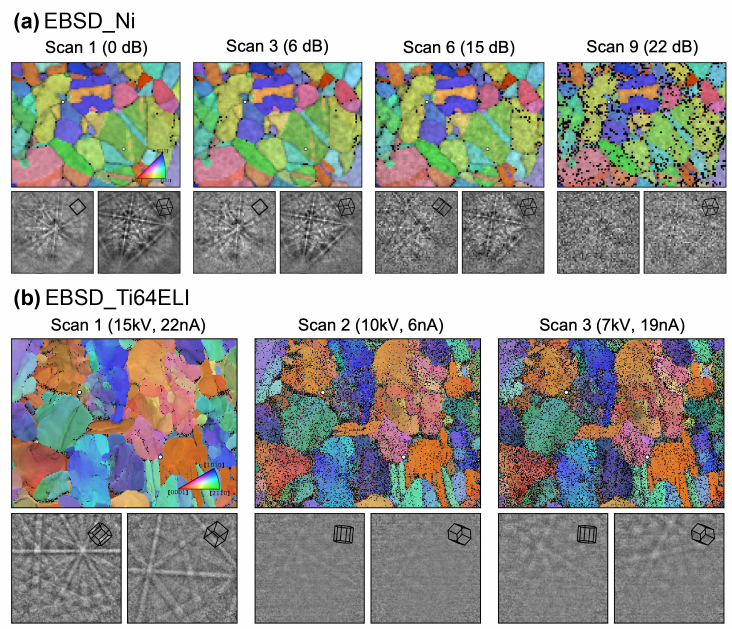}
\caption{Acquisition conditions of the two datasets: EBSD\_Ni (top; Scans 1, 3, 6 and 9) and EBSD\_Ti64ELI (bottom; Scans 1, 2 and 3), ordered as in Table~\ref{tab:datasets}. Each condition is shown as an IPF-z orientation map with two representative EBSD patterns below it.}
\label{fig:dataset_conditions_overview}
\end{figure}

The EBSD\_Ni dataset is the publicly released collection of \citet{ref7}, comprising ten EBSD scans of a recrystallized, polycrystalline pure nickel sample, all collected from the same region of interest. Camera gain was stepped from 0\,dB to 24\,dB while exposure time was reduced proportionally, as shown in Figure~\ref{fig:dataset_conditions_overview}. Each scan contains 29\,800 grayscale patterns (8-bit), which were loaded with the kikuchipy package \citep{ref7} and saved as Portable Network Graphics (PNG) images; the patterns are used at $64 \times 64$ pixels for training and evaluation. As summarized in Table~\ref{tab:datasets}, Scan\,1 is the clean ground-truth reference, Scans\,3 and 6 are used for training and validation, and Scan\,9 constitutes the test set, representing the most severely degraded condition.

\begin{table}[!htbp]
\centering
\caption{Datasets and benchmarking split used in the reported experiments.}
\label{tab:datasets}
\small
\setlength{\tabcolsep}{4pt}
\renewcommand{\arraystretch}{1.1}
\begin{tabularx}{\linewidth}{
>{\raggedright\arraybackslash}p{2.9cm}
>{\raggedright\arraybackslash}p{1.3cm}
>{\raggedright\arraybackslash}X
>{\raggedright\arraybackslash}p{2.0cm}
}
\hline
Dataset & Subset & Description & Split \\
\hline
EBSD\_Ni & Scan 1 & Camera gain: 0 dB; exposure time: 3.5 ms; clean reference. & Ground truth \\
EBSD\_Ni & Scan 3 & Camera gain: 6 dB; exposure time: 1.95 ms; slight noise. & Train/valid. \\
EBSD\_Ni & Scan 6 & Camera gain: 15 dB; exposure time: 0.65 ms; medium noise. & Train/valid. \\
EBSD\_Ni & Scan 9 & Camera gain: 22 dB; exposure time: 0.31 ms; extreme noise. & Test \\
EBSD\_Ti64ELI & Scan 1 & Accelerating voltage: 15 kV; current: 22 nA; clean reference. & Ground truth \\
EBSD\_Ti64ELI & Scan 2 & Accelerating voltage: 10 kV; current: 6 nA; extreme noise. & Train/valid. \\
EBSD\_Ti64ELI & Scan 3 & Accelerating voltage: 7 kV; current: 19 nA; medium noise. & Test \\
\hline
\end{tabularx}
\normalsize
\end{table}

For the EBSD\_Ti64ELI dataset, EBSD patterns of a commercial $\alpha$+$\beta$ Ti-6Al-4V ELI alloy were collected. The specimen, a disc in the as-received condition, was electropolished before acquisition (Figure~\ref{fig:setup}a). Patterns were recorded on a JEOL JSM-7900F field-emission SEM equipped with an Oxford Instruments Symmetry S2 EBSD detector (Figure~\ref{fig:setup}b,c), with the specimen tilted by $70^{\circ}$ toward the phosphor screen of the detector (Figure~\ref{fig:setup}d). Raw patterns were acquired at a native resolution of $512 \times 512$ pixels and post-processed with AztecCrystal software (Oxford Instruments NanoAnalysis, UK) using static and dynamic background correction~\citep{ref53,ref54}. They were then reduced to $128 \times 155$ pixels and center-cropped to $128 \times 128$ pixels to reduce storage and training cost while retaining the dominant Kikuchi band structure. The processed patterns were saved in HDF5 format and subsequently converted to PNG images for model training and evaluation. Scan points at which a noisy pattern no longer shows the bands of its clean reference were then removed with a band-matching filter (\ref{appendix:bandmatch}), which retained 157\,779 of the 278\,313 scan points. As shown in Table~\ref{tab:datasets} and Figure~\ref{fig:dataset_conditions_overview}, Scan\,1 serves as the clean reference, Scan\,2 provides the most degraded condition for training and validation, and Scan\,3 is reserved for testing.

For both materials, we evaluate under two settings. In-distribution (ID) reconstruction uses patterns held out from the training scans, so the acquisition condition is the same as in training. Out-of-distribution (OOD) reconstruction, together with all downstream indexing, uses the reserved test scan, which was acquired under a condition the model never saw (Scan 9 for EBSD\_Ni and Scan 3 for EBSD\_Ti64ELI).

All models in this study were trained on a workstation equipped with a 96-core CPU and four NVIDIA A100 80GB GPUs. The models were optimized for 47{,}000 gradient steps on the EBSD\_Ni dataset and 126{,}000 gradient steps on the EBSD\_Ti64ELI dataset. The model for the EBSD\_Ni dataset used a batch size of 256 with image resolution of $64 \times 64$ while the model for the EBSD\_Ti64ELI dataset used a batch size of 64 with $128 \times 128$ pixels. All runs employed mixed-precision training with the Adam optimizer ($\beta_1 = 0.9$, $\beta_2 = 0.999$, $\varepsilon = 10^{-8}$) at a learning rate of $1\times10^{-4}$, with a cosine learning-rate schedule and a linear warm-up over the first 500 steps. Weight decay was set to $0$ and gradients were clipped to a maximum norm of $1.0$. The forward diffusion process used $T = 1000$ total time steps with a cosine $\bar{\alpha}_t$ (noise-level) schedule and $\epsilon$-prediction parameterization; inference used deterministic DDIM sampling \citep{ref27} ($\eta = 0$) with 20 reverse steps. The backbone is a six-level U-Net with a base width of 128 channels (128, 128, 256, 256, 512, and 512 channels from the highest to the lowest resolution). The RSA modules, each with four attention heads, were inserted at the third and fourth resolution levels of the encoder and decoder. The Radon-domain auxiliary loss weight was set to $\lambda_{\mathrm{rad}} = 0.1$ for EBSD\_Ni and $\lambda_{\mathrm{rad}} = 1.0$ for EBSD\_Ti64ELI, reflecting the weaker band contrast of the EBSD\_Ti64ELI patterns.

\subsection{Evaluation criteria}
\label{sec:evaluation}
We evaluate the methods with image-fidelity and downstream-indexing metrics. Peak signal-to-noise ratio (PSNR) and structural similarity (SSIM) assess reconstruction fidelity and are reported separately for ID and OOD test conditions. Downstream indexing quality, obtained by re-indexing the restored patterns with PyEBSDIndex~\citep{ref6}, is summarized by the indexing success rate (ISR), the mean angular deviation (MAD), the mean misorientation against the clean reference (Misori.), and the fraction of points indexed within $1^\circ$ of the reference orientation (\%$<$1$^\circ$). The ISR is the percentage of scan points for which the indexer returns a valid orientation solution, and the \%$<$1$^\circ$ metric is the percentage of points whose misorientation from the clean-reference orientation falls below $1^\circ$. Both are computed over the full OOD test scan. We additionally report orientation maps, orientation-error distributions, and the dependence of misorientation on the input confidence index (CI) for qualitative and task-level validation.

The CI is a per-pattern reliability score returned by the indexer. PyEBSDIndex ranks candidate orientations by band-triplet voting, and CI reflects the margin by which the best solution outvotes its closest competitor, ranging from $0$ (ambiguous, and potentially misindexed) to $1$~\citep{ref6}. We use it to annotate individual patterns and as a proxy for input pattern quality in the downstream comparisons of Section~\ref{sec:downstream}.

The MAD is the mean angular deviation, in degrees, between the detected Kikuchi band positions and those predicted by the best-fit indexed orientation~\citep{ref6}. It quantifies how well the recovered orientation geometrically explains the bands actually detected in a pattern, and therefore measures the internal self-consistency of a single indexing solution, whereas misorientation measures agreement with the clean reference.

Misorientation between a predicted orientation $\hat{R}$ and the ground-truth orientation $R^{*}$ is computed as the minimum rotation angle over all symmetry operators $g \in \mathcal{G}$ of the crystal system:
\begin{equation}
\Delta \theta(\hat{R},R^{\ast}) \;=\; \min_{g\in\mathcal{G}} \; \cos^{-1}\!\left(\frac{\mathrm{tr}(g\,\hat{R}\,R^{\ast -1})-1}{2}\right).
\label{eq:misorientation}
\end{equation}
In all experiments, the ground-truth crystal orientations used for misorientation computation were obtained by indexing the corresponding clean reference scans with PyEBSDIndex~\citep{ref6}.

\section{Results and discussion}
\label{sec:results}
\subsection{EBSD pattern restoration performance}

\begin{figure}[!h]
\centering
\includegraphics[width=0.95\textwidth]{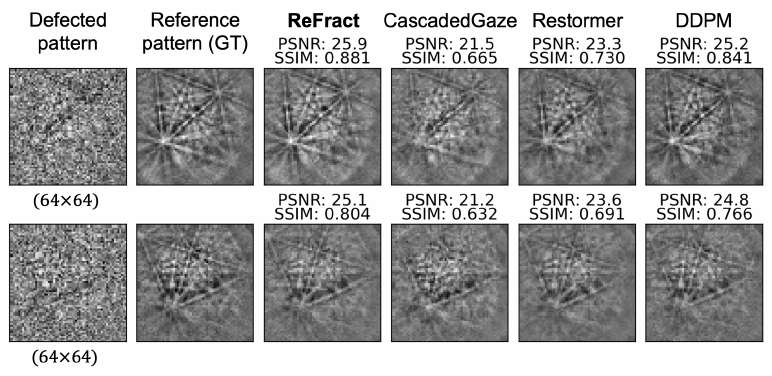}
\caption{Qualitative restoration comparison on the EBSD\_Ni test scan. Rows show two representative test patterns; columns are, from left to right, the defective input, the clean reference (GT), ReFract, CascadedGaze, Restormer, and DDPM. Per-example PSNR and SSIM are annotated above each restored pattern.}
\label{fig:ni_qualitative_restoration_comparison}
\end{figure}

Figure~\ref{fig:ni_qualitative_restoration_comparison} compares representative EBSD\_Ni test patterns restored by ReFract, CascadedGaze, Restormer, and DDPM, alongside the defective input and the clean reference. Across the examples, ReFract produces Kikuchi band traces that closely match the clean reference. Band edges are sharper and band intersections more stable, and the diffuse background haze is more thoroughly suppressed. CascadedGaze shows visible over-smoothing of fine band details, and although Restormer improves structural restoration, it still leaves residual contrast artifacts. DDPM attains reconstruction quality closer to that of ReFract but introduces minor textural inconsistencies that become apparent at band crossings.

\begin{figure}[!h]
\centering
\includegraphics[width=\textwidth]{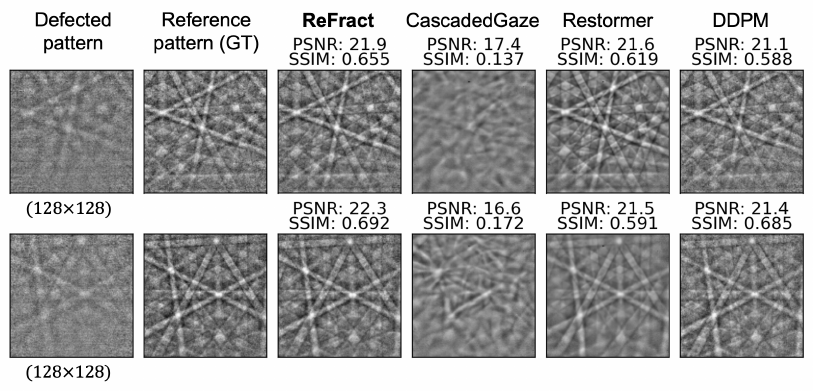}
\caption{Qualitative restoration comparison on the EBSD\_Ti64ELI test scan, arranged as in Figure~\ref{fig:ni_qualitative_restoration_comparison}. Per-example PSNR and SSIM are annotated above each restored pattern.}
\label{fig:ti64_qualitative_restoration_comparison}
\end{figure}

Figure~\ref{fig:ti64_qualitative_restoration_comparison} shows the same comparison on the EBSD\_Ti64ELI test scan, which is more challenging because the bands are weaker and the background less uniform. Several regions also contain fine structures that are easily over-smoothed during image processing. In the first case, ReFract suppresses the coarse speckle pattern while keeping the dominant Kikuchi band traces sharper and more continuous than the baselines do. In the second case, where the bands are faint and partially obscured by noise, ReFract more effectively preserves low-contrast line features rather than smoothing them into a flat background. Overall, the qualitative trend is consistent. ReFract provides the most balanced trade-off between aggressive denoising and preservation of crystallographically  meaningful band geometry.

Table~\ref{tab:quantitative_comparison} reports reconstruction fidelity under both ID and OOD acquisition conditions, and Table~\ref{tab:indexing_comparison} reports the downstream indexing quality on the OOD test scan. On EBSD\_Ni, ReFract ranks first on all four reconstruction settings, achieving the highest ID PSNR (30.51\,dB), ID SSIM (0.942), OOD PSNR (26.04\,dB), and OOD SSIM (0.856). On EBSD\_Ti64ELI, the reconstruction ranking is less favorable. Restormer records the highest PSNR under both conditions (ID 21.73 vs.\ 21.21\,dB; OOD 20.12 vs.\ 19.25\,dB) as well as the highest OOD SSIM (0.348 vs.\ 0.343), and ReFract leads only on ID SSIM (0.473). The image-fidelity advantage of ReFract is therefore clear on EBSD\_Ni, where the degradation is more controlled, but not on EBSD\_Ti64ELI, where acquisition variability is higher and the transformer baseline is competitive. However, ReFract attains the best downstream indexing metrics on both materials even where it trails on image fidelity. It records the highest ISR and the largest fraction of sub-degree points, together with the lowest MAD and mean misorientation. On EBSD\_Ti64ELI it raises ISR to 96.1\% and lowers mean misorientation to 1.10$^\circ$ (against 1.76$^\circ$ for the next-best Restormer), and on EBSD\_Ni it reaches 98.4\% ISR with a 0.211$^\circ$ mean misorientation. This indicates that the projection-domain prior preferentially improves the quantity that governs downstream EBSD interpretation, the angular accuracy of the recovered orientations, rather than perceptual similarity alone.

\begin{table}[!h]
\centering
\caption{Reconstruction fidelity of restoration methods on the EBSD\_Ni and EBSD\_Ti64ELI datasets, evaluated on in-distribution (ID) and out-of-distribution (OOD) test conditions. Higher PSNR and SSIM are better; the best value in each column (per dataset) is \textbf{bold}.}
\label{tab:quantitative_comparison}
\footnotesize
\setlength{\tabcolsep}{4pt}
\renewcommand{\arraystretch}{1.15}
\begin{tabular}{l l c c c c}
\hline
 & & \multicolumn{2}{c}{\textit{ID}} & \multicolumn{2}{c}{\textit{OOD}}\\
\cmidrule(lr){3-4}\cmidrule(lr){5-6}
\textit{Dataset} & \textit{Method} & PSNR$\uparrow$ & SSIM$\uparrow$ & PSNR$\uparrow$ & SSIM$\uparrow$\\
\hline
EBSD\_Ti64ELI & Restormer        & \textbf{21.73} & 0.469          & \textbf{20.12} & \textbf{0.348}\\
   & DDPM             & 20.01          & 0.394          & 19.14          & 0.323\\
   & CascadedGaze     & 18.36          & 0.161          & 19.75          & 0.339\\
   & \textbf{ReFract} & 21.21          & \textbf{0.473} & 19.25          & 0.343\\
\hline
EBSD\_Ni & DDPM             & 27.50          & 0.933          & 24.71          & 0.837\\
   & Restormer        & 29.40          & 0.918          & 24.70          & 0.793\\
   & CascadedGaze     & 18.30          & 0.298          & 23.07          & 0.688\\
   & \textbf{ReFract} & \textbf{30.51} & \textbf{0.942} & \textbf{26.04} & \textbf{0.856}\\
\hline
\end{tabular}
\end{table}

\begin{table}[!h]
\centering
\caption{Downstream indexing quality on the out-of-distribution test scans (EBSD\_Ti64ELI Scan~3 and EBSD\_Ni Scan~9), obtained by re-indexing the restored patterns with PyEBSDIndex. ISR: indexing success rate; MAD: mean angular deviation; Misori.: mean misorientation from the clean-reference orientation; \%$<$1$^{\circ}$: fraction of points within $1^{\circ}$ of the clean-reference orientation. Arrows indicate whether higher ($\uparrow$) or lower ($\downarrow$) is better; the best restored-pattern value in each column (per dataset) is \textbf{bold}.}
\label{tab:indexing_comparison}
\footnotesize
\setlength{\tabcolsep}{4pt}
\renewcommand{\arraystretch}{1.15}
\begin{tabular}{l l c c c c}
\hline
\textit{Dataset} & \textit{Method} & ISR\,\%$\uparrow$ & MAD$^{\circ}\downarrow$ & Misori. (deg)$\downarrow$ & \%$<$1$^{\circ}\uparrow$\\
\hline
EBSD\_Ti64ELI  & Defective scan       & 73.4          & 0.745          & 33.6          & 18.04\\
            & Restormer        & 94.9          & 0.420          & 1.76          & 37.98\\
            & CascadedGaze     & 87.9          & 0.427          & 4.13          & 33.98\\
            & DDPM             & 94.7          & 0.415          & 1.80          & 38.48\\
            & \textbf{ReFract} & \textbf{96.1} & \textbf{0.391} & \textbf{1.10} & \textbf{47.49}\\
\hline
EBSD\_Ni & Defective scan       & 82.4          & 0.673          & 0.670         & 60.87\\
            & Restormer        & 96.5          & 0.472          & 0.270         & 86.92\\
            & CascadedGaze     & 94.1          & 0.488          & 0.326         & 73.57\\
            & DDPM             & 97.4          & 0.451          & 0.248         & 89.42\\
            & \textbf{ReFract} & \textbf{98.4} & \textbf{0.423} & \textbf{0.211} & \textbf{92.65}\\
\hline
\end{tabular}
\end{table}

\subsection{Downstream EBSD indexing performance}
\label{sec:downstream}
Beyond image-level fidelity, the practical question is whether restoration improves the downstream indexing itself. We therefore re-index the restored patterns with PyEBSDIndex and examine the resulting inverse pole figure (IPF) orientation maps for both materials. For the more challenging EBSD\_Ti64ELI scan, we also examine the orientation-error distribution and the dependence of misorientation on input pattern quality. Within each IPF-z map, we select two representative EBSD patterns to show how pattern quality affects indexing accuracy.

\begin{figure}[!p]
\centering
\includegraphics[height=0.86\textheight]{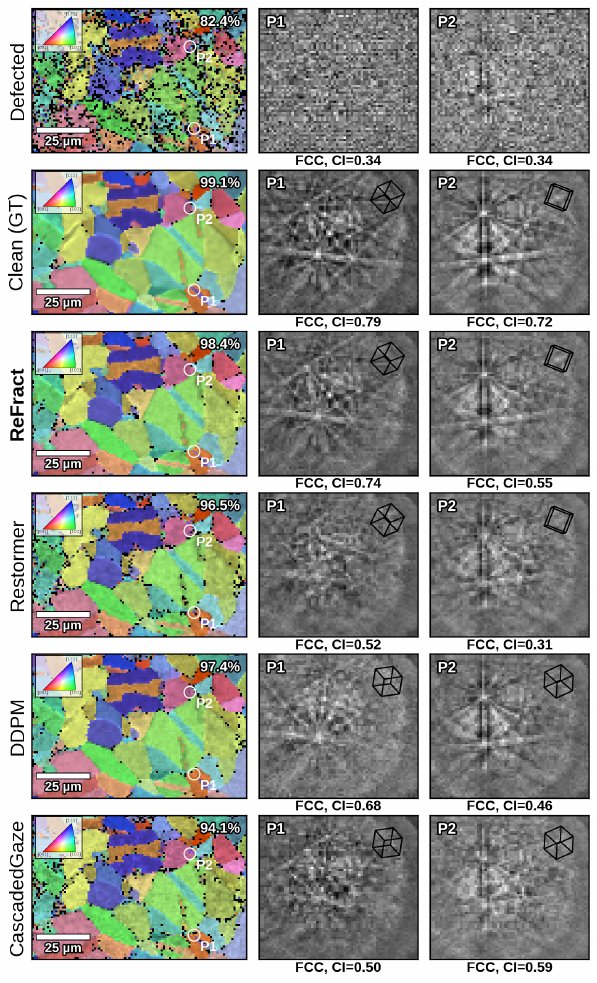}
\caption{IPF-z maps and the EBSD patterns at positions P1 and P2 on the EBSD\_Ni test scan. Rows compare the defective scan, the clean reference (GT), ReFract, and the Restormer, DDPM, and CascadedGaze baselines. The percentage in each map is the indexing success rate; patterns are labeled with their indexed phase and confidence index (CI).}
\label{fig:ni_orientation_ebsp_comparison}
\end{figure}

\begin{figure}[!p]
\centering
\includegraphics[height=0.86\textheight]{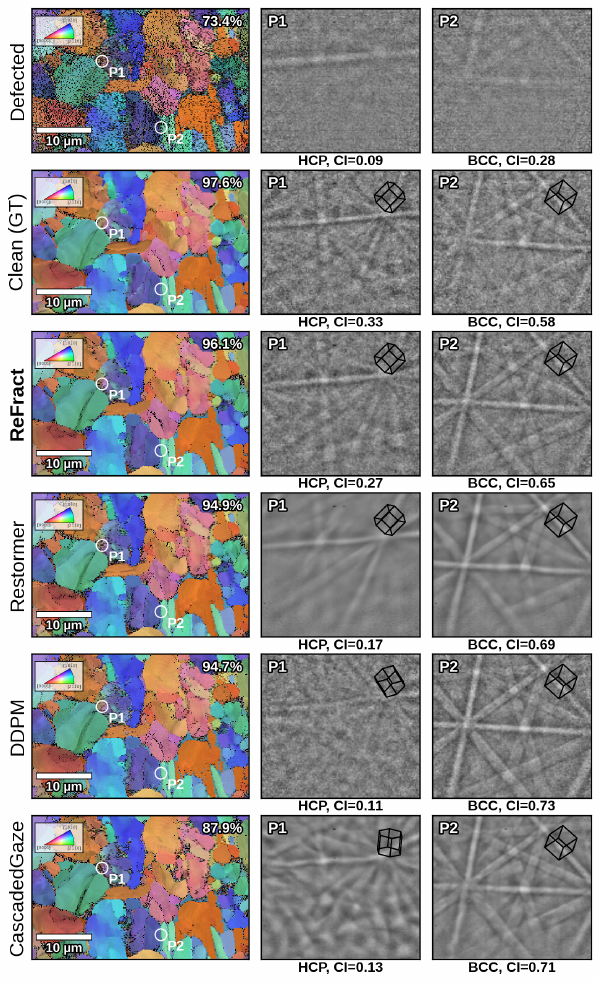}
\caption{IPF-z maps and the EBSD patterns at positions P1 and P2 on the EBSD\_Ti64ELI test scan, arranged as in Figure~\ref{fig:ni_orientation_ebsp_comparison}. P1 lies in an HCP ($\alpha$) grain and P2 in a BCC ($\beta$) grain.}
\label{fig:ti64_orientation_ebsp_comparison}
\end{figure}

Figure~\ref{fig:ni_orientation_ebsp_comparison} shows, for each method, the IPF orientation map together with two representative EBSD patterns extracted at the labeled positions P1 and P2 of the EBSD\_Ni test scan, both of which lie in FCC grains. The ReFract IPF map exhibits the highest spatial coherence with the ground truth. Grain boundaries are sharply defined, the orientation color within each grain is uniform, and only a few misindexed pixels appear as isolated color outliers. The accompanying P1 and P2 patterns, restored by ReFract, exhibit sharper Kikuchi band traces and more stable band intersections than the baseline methods. This preservation of structural detail explains the improvement in indexing confidence, since the downstream algorithm receives patterns with clearer crystallographic features rather than smoother, geometrically degraded images.

Likewise, Figure~\ref{fig:ti64_orientation_ebsp_comparison} shows the same downstream comparison for the EBSD\_Ti64ELI dataset, where the indexing problem is more challenging and the benefit of geometry-aware restoration becomes even more pronounced. Here, ReFract again yields the most coherent orientation maps with fewer scattered errors and less patchy local variation. The representative P1 and P2 patterns lie in HCP ($\alpha$) and BCC ($\beta$) grains, respectively. Restored by ReFract, they show a better balance of band contrast and smoothness than the baseline restorations.
This result is consistent with the earlier misorientation comparison: even when alternative methods achieve competitive PSNR or SSIM values, ReFract better preserves the critical band geometry that controls orientation recovery.

\begin{figure}[!htbp]
\centering
\includegraphics[width=0.90\textwidth]{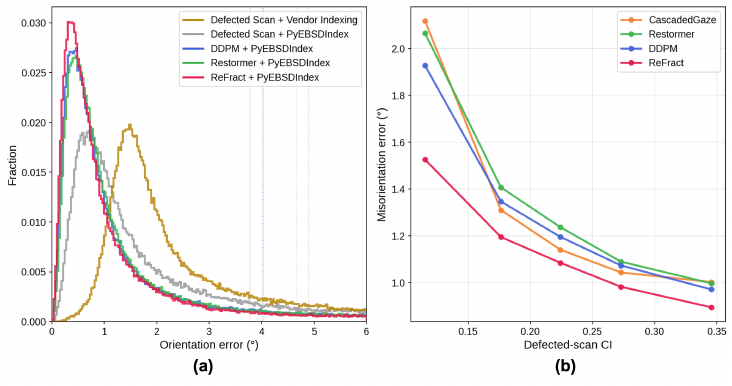}
\caption{Downstream orientation accuracy on the EBSD\_Ti64ELI test scan (Scan~3). (a)~Orientation-error probability density per method; dotted vertical lines mark each method's 95th-percentile error, and the defective scan is shown twice, as indexed by the vendor software (AztecCrystal) and by PyEBSDIndex. (b)~Median misorientation in each bin of the defective-scan confidence index, used here as a proxy for input pattern quality.}
\label{fig:misorientation_ti}
\end{figure}

Figure~\ref{fig:misorientation_ti} examines downstream orientation accuracy on the more challenging EBSD\_Ti64ELI scan. In panel~(a), all restoration methods collapse the broad, right-shifted error distribution of the defective scan, which peaks near $1.5^\circ$ under vendor indexing, toward a sharp peak below $0.5^\circ$. ReFract attains the leftmost, tallest peak and the lowest mean error of all compared methods, indicating that projection-guided restoration recovers orientations that agree most closely with the clean reference. Panel~(b) stratifies the median misorientation by the confidence index of the input defective pattern, thereby separating restoration quality from input difficulty. ReFract yields the lowest orientation error across the entire input-quality range, and its margin is largest on the hardest, lowest-CI patterns (roughly $1.5^\circ$ versus $2.1^\circ$ for CascadedGaze and Restormer at the lowest input CI), where restoration matters most. The projection-domain prior therefore improves indexing across all input-quality bins, not only on average. The same analysis is less discriminating on the EBSD\_Ni scan, where indexing is already reliable at the defective-scan level (82.4\% ISR) and the differences between restoration methods are correspondingly smaller; it is reported in \ref{appendix:misorientation_ni}.

\subsection{Component analysis}

Table~\ref{tab:ablation} reports an ablation over the Radon-domain self-attention (RSA) module and the Radon-domain loss $\mathcal{L}_{\mathrm{rad}}$, starting from the plain conditional diffusion backbone, which contains neither component. On EBSD\_Ni every reported metric improves monotonically as the two components are added. ISR rises from $97.4\%$ to $98.2\%$ and then to $98.4\%$, MAD falls from $0.451^{\circ}$ to $0.433^{\circ}$ and then to $0.423^{\circ}$, mean misorientation from $0.243^{\circ}$ to $0.220^{\circ}$ and then to $0.211^{\circ}$, and reconstruction from $23.64$ to $24.67$ and then to $26.04$~dB PSNR ($0.813 \rightarrow 0.839 \rightarrow 0.856$ SSIM). RSA alone  already improves both band-geometry recovery and pixel fidelity, and the projection-domain loss adds a further gain on top of it. The same ordering holds on EBSD\_Ti64ELI for ISR ($94.9 \rightarrow 95.2 \rightarrow 96.1\%$), mean misorientation ($1.21^{\circ} \rightarrow 1.15^{\circ} \rightarrow 1.10^{\circ}$), and reconstruction, with the full model attaining the best value on every metric for both datasets.

\begin{table}[h]
\centering
\caption{Ablation of ReFract on the EBSD\_Ni and EBSD\_Ti64ELI datasets. RSA: Radon-domain self-attention (at the third and fourth U-Net levels); $\mathcal{L}_{\mathrm{rad}}$: Radon-domain loss with weight $\lambda$; the row with both components enabled is the full ReFract model. ISR: indexing success rate; MAD: mean angular deviation; Misori.: mean misorientation from the clean-reference orientation; recon.: reconstruction PSNR / SSIM. Best value per dataset block is \textbf{bold}.}
\label{tab:ablation}
\footnotesize
\setlength{\tabcolsep}{5pt}
\renewcommand{\arraystretch}{1.2}
\resizebox{\linewidth}{!}{%
\begin{tabular}{l c c c c c c}
\toprule
\textit{Dataset} & \multicolumn{2}{c}{\textit{Components}} & \multicolumn{4}{c}{\textit{Metrics}}\\
\cmidrule(lr){2-3}\cmidrule(lr){4-7}
 & RSA & $\mathcal{L}_{\mathrm{rad}}$ & ISR\,\%$\uparrow$ & MAD$^{\circ}\downarrow$ & Misori. (deg)$\downarrow$ & recon.\ PSNR / SSIM\\
\midrule
\multirow{3}{*}{EBSD\_Ti64ELI}
 & \xmark & \xmark~($\lambda{=}0$)   & 94.9 & 0.415 & 1.21 & 19.14 / 0.323\\
 & \cmark & \xmark~($\lambda{=}0$)   & 95.2 & 0.417 & 1.15 & 19.17 / 0.332\\
 & \cmark & \cmark~($\lambda{=}1$)   & \textbf{96.1} & \textbf{0.391} & \textbf{1.10} & \textbf{19.25 / 0.343}\\
\midrule
\multirow{3}{*}{EBSD\_Ni}
 & \xmark & \xmark~($\lambda{=}0$)   & 97.4 & 0.451 & 0.243 & 23.64 / 0.813\\
 & \cmark & \xmark~($\lambda{=}0$)   & 98.2 & 0.433 & 0.220 & 24.67 / 0.839\\
 & \cmark & \cmark~($\lambda{=}0.1$) & \textbf{98.4} & \textbf{0.423} & \textbf{0.211} & \textbf{26.04 / 0.856}\\
\bottomrule
\end{tabular}%
}
\end{table}

\section{Conclusions}
\label{sec:conclusions}
This paper presented ReFract, a projection-guided diffusion framework for restoring noisy EBSD patterns. By integrating Radon-domain self-attention and a projection-domain consistency loss into a conditional diffusion backbone, ReFract explicitly exploits the line geometry of Kikuchi bands throughout both training and inference. Experiments on the EBSD\_Ni and EBSD\_Ti64ELI datasets, spanning ID and OOD acquisition conditions, show that this design improves image-fidelity metrics (PSNR and SSIM) on nickel and achieves the lowest mean misorientation and the highest ISR on both materials. The resulting orientation maps are more coherent than those of representative convolutional, transformer, and diffusion baselines. On EBSD\_Ti64ELI the advantage is confined to the downstream indexing metrics, since Restormer attains slightly higher PSNR and out-of-distribution SSIM there. The ablation shows that the two projection-domain components improve every reported metric on EBSD\_Ni and the ISR, mean misorientation, and reconstruction fidelity on EBSD\_Ti64ELI, with the attention module and the projection-domain loss contributing incrementally. These findings indicate that crystallographic imaging benefits from restoration objectives aligned with the physics of downstream interpretation. The current validation is limited to two metallic materials, and generalization to ceramics, minerals, or semiconductors with different band-contrast characteristics remains to be investigated. Future work will explore uncertainty-aware restoration and joint optimization with indexing backends.

\section*{Acknowledgements}
This research was supported by the Strategic Research Program (PNKB300) and Basic Research Program (PNKB150) of the Korea Institute of Materials Science funded by the Ministry of Science and ICT. The funders had no role in study design, data collection and analysis, decision to publish, or preparation of the manuscript.

\section*{CRediT authorship contribution statement}
HHNN: Writing -- original draft, Methodology, Software, Visualization, Investigation. CHL: Writing -- original draft, Data curation, Software, Formal analysis, Visualization. JJ: Methodology, Validation, Writing -- review \& editing. EYK: Software, Data curation. KS: Investigation, Resources, Validation. SWL: Data curation, Resources. SHK: Resources, Conceptualization, Supervision. HWL: Writing -- review \& editing, Validation, Supervision, Resources, Methodology, Funding acquisition, Conceptualization.

\section*{Declaration of competing interest}
The authors declare that they have no competing interests.

\section*{Data availability}
The EBSD\_Ni dataset used in this study is the publicly released collection of \citet{ref7} and can be downloaded at \url{https://doi.org/10.5281/zenodo.3265037}. 
The EBSD\_Ti64ELI dataset of the Ti-6Al-4V ELI alloy used in this study, including the raw HDF5 patterns and post-processed patterns, will be made publicly available upon acceptance of the manuscript.

\section*{Code availability}
The implementation of ReFract and the training and evaluation scripts for both the EBSD\_Ni and EBSD\_Ti64ELI datasets will be made publicly available upon acceptance of the manuscript. 

\section*{Declaration of generative AI and AI-assisted technologies in the manuscript preparation process}
During the preparation of this work the authors used Claude (Anthropic) to improve the language and readability of the manuscript. After using this tool, the authors reviewed and edited the content as needed and take full responsibility for the content of the published article.

\bibliographystyle{elsarticle-harv}
\bibliography{references}

\begin{thebibliography}{38}
\expandafter\ifx\csname natexlab\endcsname\relax\def\natexlab#1{#1}\fi
\providecommand{\url}[1]{\texttt{#1}}
\providecommand{\href}[2]{#2}
\providecommand{\path}[1]{#1}
\providecommand{\DOIprefix}{doi:}
\providecommand{\ArXivprefix}{arXiv:}
\providecommand{\URLprefix}{URL: }
\providecommand{\Pubmedprefix}{pmid:}
\providecommand{\doi}[1]{\href{http://dx.doi.org/#1}{\path{#1}}}
\providecommand{\Pubmed}[1]{\href{pmid:#1}{\path{#1}}}
\providecommand{\bibinfo}[2]{#2}
\ifx\xfnm\relax \def\xfnm[#1]{\unskip,\space#1}\fi
\bibitem[{Adams et~al.(1993)Adams, Wright and Kunze}]{ref1}
\bibinfo{author}{Adams, B.L.}, \bibinfo{author}{Wright, S.I.},
  \bibinfo{author}{Kunze, K.}, \bibinfo{year}{1993}.
\newblock \bibinfo{title}{Orientation imaging: The emergence of a new
  microscopy}.
\newblock \bibinfo{journal}{Metallurgical Transactions A} \bibinfo{volume}{24},
  \bibinfo{pages}{819--831}.
\newblock \DOIprefix\doi{10.1007/BF02656503}.
\bibitem[{Andrews et~al.(2023)Andrews, Strantza, Calta, Matthews and
  Taheri}]{ref8}
\bibinfo{author}{Andrews, C.E.}, \bibinfo{author}{Strantza, M.},
  \bibinfo{author}{Calta, N.P.}, \bibinfo{author}{Matthews, M.J.},
  \bibinfo{author}{Taheri, M.L.}, \bibinfo{year}{2023}.
\newblock \bibinfo{title}{A denoising autoencoder for improved {Kikuchi}
  pattern quality and indexing in electron backscatter diffraction}.
\newblock \bibinfo{journal}{Ultramicroscopy} \bibinfo{volume}{253},
  \bibinfo{pages}{113810}.
\newblock \DOIprefix\doi{10.1016/j.ultramic.2023.113810}.
\bibitem[{{\AA}nes et~al.(2020){\AA}nes, Hjelen, S{\o}rensen, van Helvoort and
  Marthinsen}]{ref7}
\bibinfo{author}{{\AA}nes, H.W.}, \bibinfo{author}{Hjelen, J.},
  \bibinfo{author}{S{\o}rensen, B.E.}, \bibinfo{author}{van Helvoort, A.T.J.},
  \bibinfo{author}{Marthinsen, K.}, \bibinfo{year}{2020}.
\newblock \bibinfo{title}{Processing and indexing of electron backscatter
  patterns using open-source software}.
\newblock \bibinfo{journal}{IOP Conference Series: Materials Science and
  Engineering} \bibinfo{volume}{891}, \bibinfo{pages}{012002}.
\newblock \DOIprefix\doi{10.1088/1757-899X/891/1/012002}.
\bibitem[{Bastek et~al.(2025)Bastek, Sun and Kochmann}]{ref31}
\bibinfo{author}{Bastek, J.H.}, \bibinfo{author}{Sun, W.},
  \bibinfo{author}{Kochmann, D.M.}, \bibinfo{year}{2025}.
\newblock \bibinfo{title}{Physics-informed diffusion models}, in:
  \bibinfo{booktitle}{International Conference on Learning Representations
  (ICLR)}.
\newblock \URLprefix
  \url{https://proceedings.iclr.cc/paper_files/paper/2025/hash/096347b4efc264ae7f07742fea34af1f-Abstract-Conference.html}.
\bibitem[{Brewick et~al.(2019)Brewick, Wright and Rowenhorst}]{ref46}
\bibinfo{author}{Brewick, P.T.}, \bibinfo{author}{Wright, S.I.},
  \bibinfo{author}{Rowenhorst, D.J.}, \bibinfo{year}{2019}.
\newblock \bibinfo{title}{{NLPAR}: Non-local smoothing for enhanced {EBSD}
  pattern indexing}.
\newblock \bibinfo{journal}{Ultramicroscopy} \bibinfo{volume}{200},
  \bibinfo{pages}{50--61}.
\newblock \DOIprefix\doi{10.1016/j.ultramic.2019.02.013}.
\bibitem[{Callahan and De~Graef(2013)}]{ref-emsoft}
\bibinfo{author}{Callahan, P.G.}, \bibinfo{author}{De~Graef, M.},
  \bibinfo{year}{2013}.
\newblock \bibinfo{title}{Dynamical electron backscatter diffraction patterns.
  {Part I}: Pattern simulations}.
\newblock \bibinfo{journal}{Microscopy and Microanalysis} \bibinfo{volume}{19},
  \bibinfo{pages}{1255--1265}.
\newblock \DOIprefix\doi{10.1017/S1431927613001840}.
\bibitem[{Chen et~al.(2015)Chen, Park, Wei, Newstadt, Jackson, Simmons,
  De~Graef and Hero}]{ref5}
\bibinfo{author}{Chen, Y.H.}, \bibinfo{author}{Park, S.U.},
  \bibinfo{author}{Wei, D.}, \bibinfo{author}{Newstadt, G.},
  \bibinfo{author}{Jackson, M.A.}, \bibinfo{author}{Simmons, J.P.},
  \bibinfo{author}{De~Graef, M.}, \bibinfo{author}{Hero, A.O.},
  \bibinfo{year}{2015}.
\newblock \bibinfo{title}{A dictionary approach to electron backscatter
  diffraction indexing}.
\newblock \bibinfo{journal}{Microscopy and Microanalysis} \bibinfo{volume}{21},
  \bibinfo{pages}{739--752}.
\newblock \DOIprefix\doi{10.1017/S1431927615000756}.
\bibitem[{Czyzewski et~al.(2021)Czyzewski, Krawiec, Brzezinski, Porebski and
  Minor}]{czyzewski2021xrd}
\bibinfo{author}{Czyzewski, A.}, \bibinfo{author}{Krawiec, F.},
  \bibinfo{author}{Brzezinski, D.}, \bibinfo{author}{Porebski, P.J.},
  \bibinfo{author}{Minor, W.}, \bibinfo{year}{2021}.
\newblock \bibinfo{title}{Detecting anomalies in {X}-ray diffraction images
  using convolutional neural networks}.
\newblock \bibinfo{journal}{Expert Systems with Applications}
  \bibinfo{volume}{174}, \bibinfo{pages}{114740}.
\newblock \DOIprefix\doi{10.1016/j.eswa.2021.114740}.
\bibitem[{Deng et~al.(2025)Deng, Wang, Shan, He, Du and Wang}]{deng2025coodudo}
\bibinfo{author}{Deng, Z.}, \bibinfo{author}{Wang, Z.}, \bibinfo{author}{Shan,
  Y.}, \bibinfo{author}{He, G.}, \bibinfo{author}{Du, T.},
  \bibinfo{author}{Wang, S.}, \bibinfo{year}{2025}.
\newblock \bibinfo{title}{{COO-DuDo}: computation overhead optimization methods
  for dual-domain sparse-view {CT} reconstruction}.
\newblock \bibinfo{journal}{Expert Systems with Applications}
  \bibinfo{volume}{286}, \bibinfo{pages}{128109}.
\newblock \DOIprefix\doi{10.1016/j.eswa.2025.128109}.
\bibitem[{Dingley et~al.(2005)Dingley, Wright and Nowell}]{ref54}
\bibinfo{author}{Dingley, D.J.}, \bibinfo{author}{Wright, S.I.},
  \bibinfo{author}{Nowell, M.M.}, \bibinfo{year}{2005}.
\newblock \bibinfo{title}{Dynamic background correction of electron backscatter
  diffraction patterns}.
\newblock \bibinfo{journal}{Microscopy and Microanalysis} \bibinfo{volume}{11},
  \bibinfo{pages}{528--529}.
\newblock \DOIprefix\doi{10.1017/S1431927605506676}.
\bibitem[{Duda and Hart(1972)}]{ref29}
\bibinfo{author}{Duda, R.O.}, \bibinfo{author}{Hart, P.E.},
  \bibinfo{year}{1972}.
\newblock \bibinfo{title}{Use of the {Hough} transformation to detect lines and
  curves in pictures}.
\newblock \bibinfo{journal}{Communications of the ACM} \bibinfo{volume}{15},
  \bibinfo{pages}{11--15}.
\newblock \DOIprefix\doi{10.1145/361237.361242}.
\bibitem[{Falaleev and Orlov(2025)}]{ref17}
\bibinfo{author}{Falaleev, N.}, \bibinfo{author}{Orlov, N.},
  \bibinfo{year}{2025}.
\newblock \bibinfo{title}{{DIFFRACT}: Diffusion-based restoration via adaptive
  control and thresholding for diffraction imaging}, in:
  \bibinfo{booktitle}{Proceedings of the IEEE/CVF International Conference on
  Computer Vision Workshops (ICCVW)}, pp. \bibinfo{pages}{5579--5588}.
\newblock \DOIprefix\doi{10.1109/ICCVW69036.2025.00584}.
\bibitem[{Foden et~al.(2019)Foden, Collins, Wilkinson and Britton}]{ref42}
\bibinfo{author}{Foden, T.P.}, \bibinfo{author}{Collins, A.},
  \bibinfo{author}{Wilkinson, A.J.}, \bibinfo{author}{Britton, T.B.},
  \bibinfo{year}{2019}.
\newblock \bibinfo{title}{Indexing electron backscatter diffraction patterns
  with a refined template matching approach}.
\newblock \bibinfo{journal}{Ultramicroscopy} \bibinfo{volume}{207},
  \bibinfo{pages}{112845}.
\newblock \DOIprefix\doi{10.1016/j.ultramic.2019.112845}.
\bibitem[{Ghasemabadi et~al.(2024)Ghasemabadi, Janjua, Salameh, Zhou, Sun and
  Niu}]{ref13}
\bibinfo{author}{Ghasemabadi, A.}, \bibinfo{author}{Janjua, M.K.},
  \bibinfo{author}{Salameh, M.}, \bibinfo{author}{Zhou, C.},
  \bibinfo{author}{Sun, F.}, \bibinfo{author}{Niu, D.}, \bibinfo{year}{2024}.
\newblock \bibinfo{title}{{CascadedGaze}: Efficiency in global context
  extraction for image restoration}.
\newblock \bibinfo{journal}{Transactions on Machine Learning Research (TMLR)}
  \URLprefix \url{https://openreview.net/forum?id=C3FXHxMVuq}.
\bibitem[{Ho et~al.(2020)Ho, Jain and Abbeel}]{ref15}
\bibinfo{author}{Ho, J.}, \bibinfo{author}{Jain, A.}, \bibinfo{author}{Abbeel,
  P.}, \bibinfo{year}{2020}.
\newblock \bibinfo{title}{Denoising diffusion probabilistic models}, in:
  \bibinfo{booktitle}{Advances in Neural Information Processing Systems}, pp.
  \bibinfo{pages}{6840--6851}.
\newblock \URLprefix
  \url{https://proceedings.neurips.cc/paper/2020/hash/4c5bcfec8584af0d967f1ab10179ca4b-Abstract.html}.
\bibitem[{Humphreys(2001)}]{ref39}
\bibinfo{author}{Humphreys, F.J.}, \bibinfo{year}{2001}.
\newblock \bibinfo{title}{Grain and subgrain characterisation by electron
  backscatter diffraction}.
\newblock \bibinfo{journal}{Journal of Materials Science} \bibinfo{volume}{36},
  \bibinfo{pages}{3833--3854}.
\newblock \DOIprefix\doi{10.1023/A:1017973432592}.
\bibitem[{Jaderberg et~al.(2015)Jaderberg, Simonyan, Zisserman and
  Kavukcuoglu}]{ref30}
\bibinfo{author}{Jaderberg, M.}, \bibinfo{author}{Simonyan, K.},
  \bibinfo{author}{Zisserman, A.}, \bibinfo{author}{Kavukcuoglu, K.},
  \bibinfo{year}{2015}.
\newblock \bibinfo{title}{Spatial transformer networks}, in:
  \bibinfo{booktitle}{Advances in Neural Information Processing Systems}, pp.
  \bibinfo{pages}{2017--2025}.
\bibitem[{Jha et~al.(2018)Jha, Singh, Al-Bahrani, Liao, Choudhary, De~Graef and
  Agrawal}]{ref49}
\bibinfo{author}{Jha, D.K.}, \bibinfo{author}{Singh, S.},
  \bibinfo{author}{Al-Bahrani, R.}, \bibinfo{author}{Liao, W.},
  \bibinfo{author}{Choudhary, A.}, \bibinfo{author}{De~Graef, M.},
  \bibinfo{author}{Agrawal, A.}, \bibinfo{year}{2018}.
\newblock \bibinfo{title}{Extracting grain orientations from {EBSD} patterns of
  polycrystalline materials using convolutional neural networks}.
\newblock \bibinfo{journal}{Microscopy and Microanalysis} \bibinfo{volume}{24},
  \bibinfo{pages}{497--502}.
\newblock \DOIprefix\doi{10.1017/S1431927618015131}.
\bibitem[{Kaufmann and Vecchio(2024)}]{ref48}
\bibinfo{author}{Kaufmann, K.}, \bibinfo{author}{Vecchio, K.S.},
  \bibinfo{year}{2024}.
\newblock \bibinfo{title}{Autonomous materials research and design:
  Characterization}.
\newblock \bibinfo{journal}{Current Opinion in Solid State and Materials
  Science} \bibinfo{volume}{32}, \bibinfo{pages}{101192}.
\newblock \DOIprefix\doi{10.1016/j.cossms.2024.101192}.
\bibitem[{Kaufmann et~al.(2020)Kaufmann, Zhu, Rosengarten, Maryanovsky,
  Harrington, Marin and Vecchio}]{ref51}
\bibinfo{author}{Kaufmann, K.}, \bibinfo{author}{Zhu, C.},
  \bibinfo{author}{Rosengarten, A.S.}, \bibinfo{author}{Maryanovsky, D.},
  \bibinfo{author}{Harrington, T.J.}, \bibinfo{author}{Marin, E.},
  \bibinfo{author}{Vecchio, K.S.}, \bibinfo{year}{2020}.
\newblock \bibinfo{title}{Crystal symmetry determination in electron
  diffraction using machine learning}.
\newblock \bibinfo{journal}{Science} \bibinfo{volume}{367},
  \bibinfo{pages}{564--568}.
\newblock \DOIprefix\doi{10.1126/science.aay3062}.
\bibitem[{Krieger~Lassen(1998)}]{ref44}
\bibinfo{author}{Krieger~Lassen, N.C.}, \bibinfo{year}{1998}.
\newblock \bibinfo{title}{Automatic high-precision measurements of the location
  and width of {Kikuchi} bands in electron backscatter diffraction patterns}.
\newblock \bibinfo{journal}{Journal of Microscopy} \bibinfo{volume}{190},
  \bibinfo{pages}{375--391}.
\newblock \DOIprefix\doi{10.1046/j.1365-2818.1998.00330.x}.
\bibitem[{Krieger~Lassen et~al.(1992)Krieger~Lassen, Juul~Jensen and
  Conradsen}]{ref2}
\bibinfo{author}{Krieger~Lassen, N.C.}, \bibinfo{author}{Juul~Jensen, D.},
  \bibinfo{author}{Conradsen, K.}, \bibinfo{year}{1992}.
\newblock \bibinfo{title}{Image processing procedures for analysis of electron
  back scattering patterns}.
\newblock \bibinfo{journal}{Scanning Microscopy} \bibinfo{volume}{6},
  \bibinfo{pages}{115--121}.
\bibitem[{Lenthe et~al.(2019)Lenthe, Singh and De~Graef}]{ref45}
\bibinfo{author}{Lenthe, W.C.}, \bibinfo{author}{Singh, S.},
  \bibinfo{author}{De~Graef, M.}, \bibinfo{year}{2019}.
\newblock \bibinfo{title}{A spherical harmonic transform approach to the
  indexing of electron back-scattered diffraction patterns}.
\newblock \bibinfo{journal}{Ultramicroscopy} \bibinfo{volume}{207},
  \bibinfo{pages}{112841}.
\newblock \DOIprefix\doi{10.1016/j.ultramic.2019.112841}.
\bibitem[{Mani~Krishna et~al.(2023)Mani~Krishna, Madhavan, Pantawane, Banerjee
  and Dahotre}]{ref9}
\bibinfo{author}{Mani~Krishna, K.V.}, \bibinfo{author}{Madhavan, R.},
  \bibinfo{author}{Pantawane, M.V.}, \bibinfo{author}{Banerjee, R.},
  \bibinfo{author}{Dahotre, N.B.}, \bibinfo{year}{2023}.
\newblock \bibinfo{title}{Machine learning based de-noising of electron back
  scatter patterns of various crystallographic metallic materials fabricated
  using laser directed energy deposition}.
\newblock \bibinfo{journal}{Ultramicroscopy} \bibinfo{volume}{247},
  \bibinfo{pages}{113703}.
\newblock \DOIprefix\doi{10.1016/j.ultramic.2023.113703}.
\bibitem[{Nolze et~al.(2016)Nolze, Winkelmann and Boyle}]{ref43}
\bibinfo{author}{Nolze, G.}, \bibinfo{author}{Winkelmann, A.},
  \bibinfo{author}{Boyle, A.P.}, \bibinfo{year}{2016}.
\newblock \bibinfo{title}{Pattern matching approach to pseudosymmetry problems
  in electron backscatter diffraction}.
\newblock \bibinfo{journal}{Ultramicroscopy} \bibinfo{volume}{160},
  \bibinfo{pages}{146--154}.
\newblock \DOIprefix\doi{10.1016/j.ultramic.2015.10.010}.
\bibitem[{Prajapat and Alankar(2026)}]{ref-prajapat}
\bibinfo{author}{Prajapat, M.}, \bibinfo{author}{Alankar, A.},
  \bibinfo{year}{2026}.
\newblock \bibinfo{title}{Generative diffusion modeling protocols for improving
  the {Kikuchi} pattern indexing in electron backscatter diffraction}.
\newblock \bibinfo{journal}{Modelling and Simulation in Materials Science and
  Engineering} \bibinfo{volume}{34}, \bibinfo{pages}{065016}.
\newblock \DOIprefix\doi{10.1088/1361-651X/ae956a}.
\bibitem[{Radon(1986)}]{ref28}
\bibinfo{author}{Radon, J.}, \bibinfo{year}{1986}.
\newblock \bibinfo{title}{On the determination of functions from their integral
  values along certain manifolds}.
\newblock \bibinfo{journal}{IEEE Transactions on Medical Imaging}
  \bibinfo{volume}{5}, \bibinfo{pages}{170--176}.
\newblock \DOIprefix\doi{10.1109/TMI.1986.4307775}. \bibinfo{note}{translated
  by P. C. Parks from the 1917 German original.}
\bibitem[{Rowenhorst et~al.(2024)Rowenhorst, Callahan and {\AA}nes}]{ref6}
\bibinfo{author}{Rowenhorst, D.J.}, \bibinfo{author}{Callahan, P.G.},
  \bibinfo{author}{{\AA}nes, H.W.}, \bibinfo{year}{2024}.
\newblock \bibinfo{title}{Fast {Radon} transforms for high-precision {EBSD}
  orientation determination using {PyEBSDIndex}}.
\newblock \bibinfo{journal}{Journal of Applied Crystallography}
  \bibinfo{volume}{57}, \bibinfo{pages}{3--19}.
\newblock \DOIprefix\doi{10.1107/S1600576723010221}.
\bibitem[{Schwartz et~al.(2009)Schwartz, Kumar, Adams and Field}]{ref-schwartz}
\bibinfo{editor}{Schwartz, A.J.}, \bibinfo{editor}{Kumar, M.},
  \bibinfo{editor}{Adams, B.L.}, \bibinfo{editor}{Field, D.P.} (Eds.),
  \bibinfo{year}{2009}.
\newblock \bibinfo{title}{Electron Backscatter Diffraction in Materials
  Science}.
\newblock \bibinfo{edition}{2nd} ed., \bibinfo{publisher}{Springer},
  \bibinfo{address}{New York}.
\newblock \DOIprefix\doi{10.1007/978-0-387-88136-2}.
\bibitem[{Shen et~al.(2019)Shen, Pokharel, Nizolek, Kumar and Lookman}]{ref50}
\bibinfo{author}{Shen, Y.F.}, \bibinfo{author}{Pokharel, R.},
  \bibinfo{author}{Nizolek, T.J.}, \bibinfo{author}{Kumar, A.},
  \bibinfo{author}{Lookman, T.}, \bibinfo{year}{2019}.
\newblock \bibinfo{title}{Convolutional neural network-based method for
  real-time orientation indexing of measured electron backscatter diffraction
  patterns}.
\newblock \bibinfo{journal}{Acta Materialia} \bibinfo{volume}{170},
  \bibinfo{pages}{118--131}.
\newblock \DOIprefix\doi{10.1016/j.actamat.2019.03.026}.
\bibitem[{Song et~al.(2021)Song, Meng and Ermon}]{ref27}
\bibinfo{author}{Song, J.}, \bibinfo{author}{Meng, C.}, \bibinfo{author}{Ermon,
  S.}, \bibinfo{year}{2021}.
\newblock \bibinfo{title}{Denoising diffusion implicit models}, in:
  \bibinfo{booktitle}{International Conference on Learning Representations
  (ICLR)}.
\newblock \URLprefix \url{https://openreview.net/forum?id=St1giarCHLP}.
\bibitem[{Tsai et~al.(2022)Tsai, Pan and Kuo}]{ref53}
\bibinfo{author}{Tsai, Y.Y.}, \bibinfo{author}{Pan, Y.C.},
  \bibinfo{author}{Kuo, J.C.}, \bibinfo{year}{2022}.
\newblock \bibinfo{title}{Polynomial fitting method of background correction
  for electron backscatter diffraction patterns}.
\newblock \bibinfo{journal}{Scientific Reports} \bibinfo{volume}{12},
  \bibinfo{pages}{399}.
\newblock \DOIprefix\doi{10.1038/s41598-021-04407-0}.
\bibitem[{Weigert et~al.(2018)Weigert, Schmidt, Boothe, M{\"u}ller, Dibrov,
  Jain, Wilhelm, Schmidt, Broaddus, Culley, Rocha-Martins, Segovia-Miranda,
  Norden, Henriques, Zerial, Solimena, Rink, Tomancak, Royer, Jug and
  Myers}]{ref47}
\bibinfo{author}{Weigert, M.}, \bibinfo{author}{Schmidt, U.},
  \bibinfo{author}{Boothe, T.}, \bibinfo{author}{M{\"u}ller, A.},
  \bibinfo{author}{Dibrov, A.}, \bibinfo{author}{Jain, A.},
  \bibinfo{author}{Wilhelm, B.}, \bibinfo{author}{Schmidt, D.},
  \bibinfo{author}{Broaddus, C.}, \bibinfo{author}{Culley, S.},
  \bibinfo{author}{Rocha-Martins, M.}, \bibinfo{author}{Segovia-Miranda, F.},
  \bibinfo{author}{Norden, C.}, \bibinfo{author}{Henriques, R.},
  \bibinfo{author}{Zerial, M.}, \bibinfo{author}{Solimena, M.},
  \bibinfo{author}{Rink, J.}, \bibinfo{author}{Tomancak, P.},
  \bibinfo{author}{Royer, L.}, \bibinfo{author}{Jug, F.},
  \bibinfo{author}{Myers, E.W.}, \bibinfo{year}{2018}.
\newblock \bibinfo{title}{Content-aware image restoration: pushing the limits
  of fluorescence microscopy}.
\newblock \bibinfo{journal}{Nature Methods} \bibinfo{volume}{15},
  \bibinfo{pages}{1090--1097}.
\newblock \DOIprefix\doi{10.1038/s41592-018-0216-7}.
\bibitem[{Wilkinson and Britton(2012)}]{ref40}
\bibinfo{author}{Wilkinson, A.J.}, \bibinfo{author}{Britton, T.B.},
  \bibinfo{year}{2012}.
\newblock \bibinfo{title}{Strains, planes, and {EBSD} in materials science}.
\newblock \bibinfo{journal}{Materials Today} \bibinfo{volume}{15},
  \bibinfo{pages}{366--376}.
\newblock \DOIprefix\doi{10.1016/S1369-7021(12)70163-3}.
\bibitem[{Xie et~al.(2025)Xie, Hu, Xiao, Zhou and Duan}]{xie2025reffusion}
\bibinfo{author}{Xie, D.}, \bibinfo{author}{Hu, X.}, \bibinfo{author}{Xiao,
  H.}, \bibinfo{author}{Zhou, Y.}, \bibinfo{author}{Duan, S.},
  \bibinfo{year}{2025}.
\newblock \bibinfo{title}{Reffusion: Enhancement conditional diffusion
  framework with dual domain interaction transformer for image restoration}.
\newblock \bibinfo{journal}{Knowledge-Based Systems} \bibinfo{volume}{311},
  \bibinfo{pages}{112998}.
\newblock \DOIprefix\doi{10.1016/j.knosys.2025.112998}.
\bibitem[{Zamir et~al.(2022)Zamir, Arora, Khan, Hayat, Khan and Yang}]{ref14}
\bibinfo{author}{Zamir, S.W.}, \bibinfo{author}{Arora, A.},
  \bibinfo{author}{Khan, S.}, \bibinfo{author}{Hayat, M.},
  \bibinfo{author}{Khan, F.S.}, \bibinfo{author}{Yang, M.H.},
  \bibinfo{year}{2022}.
\newblock \bibinfo{title}{Restormer: Efficient transformer for high-resolution
  image restoration}, in: \bibinfo{booktitle}{Proceedings of the IEEE/CVF
  Conference on Computer Vision and Pattern Recognition (CVPR)}, pp.
  \bibinfo{pages}{5718--5729}.
\newblock \DOIprefix\doi{10.1109/CVPR52688.2022.00564}.
\bibitem[{Zhang et~al.(2025)Zhang, Liu, Chen and Cheng}]{zhang2025colddiff}
\bibinfo{author}{Zhang, J.}, \bibinfo{author}{Liu, G.}, \bibinfo{author}{Chen,
  J.}, \bibinfo{author}{Cheng, Y.}, \bibinfo{year}{2025}.
\newblock \bibinfo{title}{Multi-scale adaptive residual cold diffusion model
  for low-dose {CT} denoising}.
\newblock \bibinfo{journal}{Expert Systems with Applications}
  \bibinfo{volume}{294}, \bibinfo{pages}{128817}.
\newblock \DOIprefix\doi{10.1016/j.eswa.2025.128817}.
\bibitem[{Zheng et~al.(2026)Zheng, Wen, Choy and Fei}]{zheng2026ebsd}
\bibinfo{author}{Zheng, B.}, \bibinfo{author}{Wen, J.}, \bibinfo{author}{Choy,
  Y.S.}, \bibinfo{author}{Fei, C.}, \bibinfo{year}{2026}.
\newblock \bibinfo{title}{Physics-constrained {EBSD} image inpainting via
  adversarial graph learning: bridging crystallographic rules and multimodal
  deep learning}.
\newblock \bibinfo{journal}{Expert Systems with Applications}
  \bibinfo{volume}{298}, \bibinfo{pages}{129667}.
\newblock \DOIprefix\doi{10.1016/j.eswa.2025.129667}.

\end{thebibliography}

\newpage
\appendix
\setcounter{figure}{0}    

\section{EBSD Radon-indexing pipeline visualizations}
\label{appendix:radon_indexing}

\begin{figure}[!ht]
\centering
\includegraphics[width=0.5\textwidth]{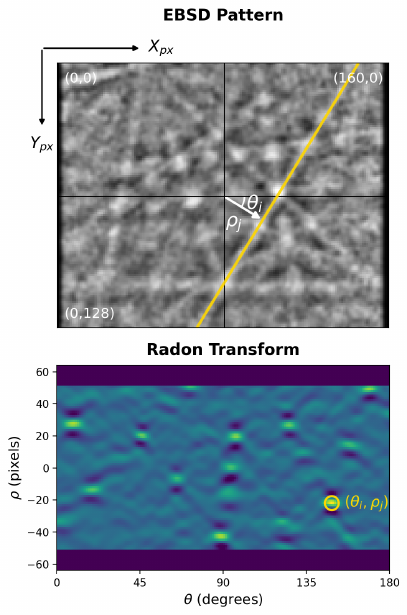}
\caption{A single Kikuchi band in an EBSD\_Ti64ELI pattern (top, yellow line at orientation $\theta_i$, offset $\rho_j$) maps to a localized peak at $(\theta_i,\rho_j)$ in the Radon domain (bottom).}
\label{fig:radon_line_to_point}
\end{figure}

\begin{figure}[H]
    \centering
    \includegraphics[width=\textwidth]{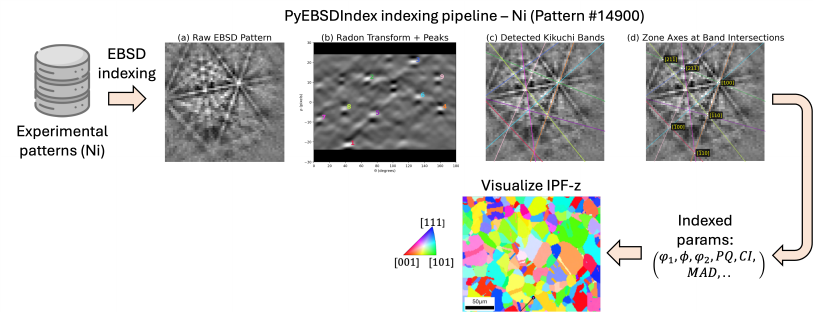}
    \caption{Radon-indexing pipeline for a representative clean EBSD\_Ni reference pattern (\#14900), shown for illustration. Left: source EBSD scan dataset. Top: pipeline stages (a)--(d). Bottom: resulting IPF orientation map.}
    \label{fig:indexing_pipeline_ni}
\end{figure}

Figure~\ref{fig:radon_line_to_point} illustrates the line-to-point property underlying Radon-based indexing. The concentration of distributed band evidence into a compact peak is what enables robust band detection under noise, and is the property exploited at the peak-detection stage~(b) of the pipeline in Figure~\ref{fig:indexing_pipeline_ni}.

\begin{figure}[H]
    \centering
    \includegraphics[width=\textwidth]{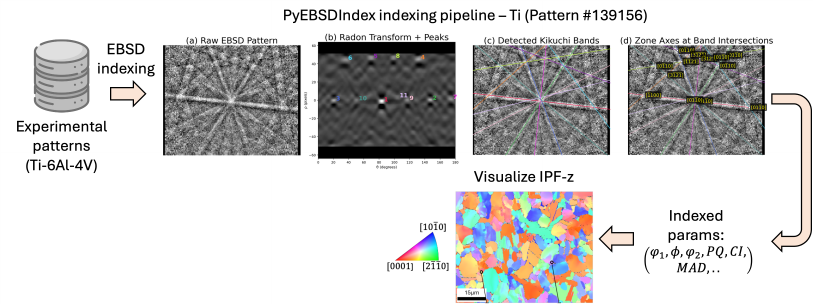}
    \caption{Radon-indexing pipeline for a representative clean EBSD\_Ti64ELI reference pattern (\#139156), shown for illustration. Left: source EBSD scan dataset. Top: pipeline stages (a)--(d). Bottom: resulting IPF orientation map.}
    \label{fig:indexing_pipeline_ti64}
\end{figure}

To illustrate how the Radon-based indexing pipeline used throughout this study converts an EBSD pattern into a crystal orientation, Figures~\ref{fig:indexing_pipeline_ni} and~\ref{fig:indexing_pipeline_ti64} show the four stages of the \texttt{PyEBSDIndex} workflow~\citep{ref6} applied to representative \emph{clean} reference patterns from the EBSD\_Ni and EBSD\_Ti64ELI datasets, respectively. Clean patterns are used here purely to make each stage of the pipeline visually unambiguous; the same pipeline is applied to noisy and restored patterns throughout the main results.

\emph{Stage~(a): input EBSD pattern.} The input is a single $H\times W$ grayscale EBSD pattern read from the source scan dataset. In these clean patterns, Kikuchi bands appear as pairs of nearly parallel bright/dark edges crossing the field of view, which makes the subsequent transform and detection steps easy to follow visually.

\emph{Stage~(b): Radon transform and peak detection.} The pattern is mapped into Radon space, where the bands collapse into compact maxima that can be located robustly even when the original image is noisy. Detected peaks are ranked by intensity and numbered in the sinogram visualization.

\emph{Stage~(c): Kikuchi band recovery.} Each detected $(\theta,\rho)$ peak is back-projected into the image plane as the unique line of pixels satisfying $\rho = x\cos\theta + y\sin\theta$, recovering one Kikuchi band per peak. Overlaying these reconstructed bands on the raw pattern allows visual inspection of which bands the indexer is actually using: clean recovery yields bands that trace the true Kikuchi edges, while noisy or spurious peaks produce lines that do not follow any Kikuchi band.

\emph{Stage~(d): zone-axis extraction and orientation indexing.} Where multiple detected bands intersect on the pattern, they geometrically encode a low-index zone axis of the crystal. The pipeline extracts the most prominent intersections, forms triplets of inter-band angles, and matches that geometric signature against a precomputed lookup table of crystallographically allowed band triplets for the candidate phase. 

The best-matching triplet fixes the crystal orientation, which is then rendered as an inverse pole figure (IPF) map at the bottom of each figure. Each figure also lists the detected band angles $\theta$ from stage~(b) and the per-pattern quality metrics reported by the indexer: the pattern quality (PQ, a measure of overall band contrast), and the CI and MAD defined in Section~\ref{sec:evaluation}.
 
\section{Band-matching filter for the EBSD\_Ti64ELI dataset}
\label{appendix:bandmatch}
\setcounter{figure}{0}

\begin{figure}[H]
    \centering
    \includegraphics[width=\textwidth]{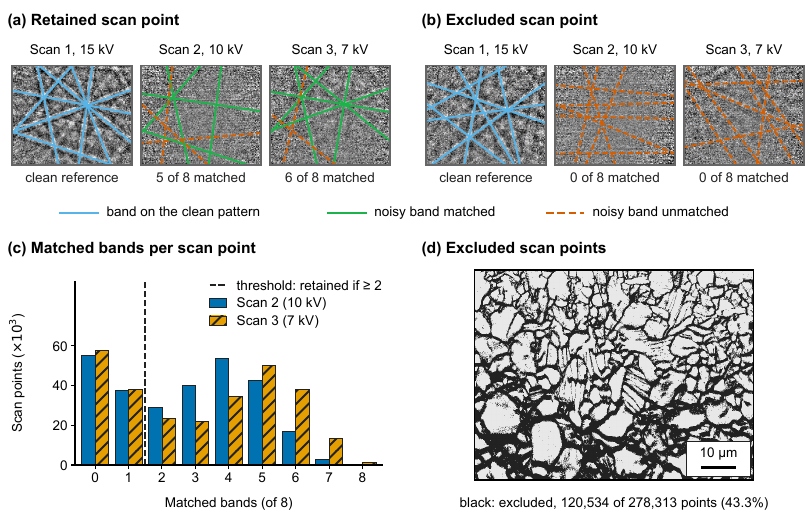}
    \caption{Band-matching filter for the EBSD\_Ti64ELI dataset. (a)~Retained and (b)~excluded scan point: the clean pattern (Scan~1) with its eight detected bands (blue), and the noisy patterns of Scans~2 and~3 with their detected bands, drawn solid green when matched to a clean-pattern band within $3^{\circ}$ and 5~pixels and dashed orange otherwise. (c)~Number of matched bands per scan point in each noisy scan; points with fewer than two matched bands in either scan were excluded. (d)~Excluded scan points (black) on the $609 \times 457$-point scan grid.}
    \label{fig:bandmatch}
\end{figure}

A noisy pattern and the clean pattern from the same scan point form a useful training pair only if both show the same Kikuchi bands. For the EBSD\_Ti64ELI dataset, this was checked at every scan point on the $128 \times 155$-pixel patterns, before the central $128 \times 128$ crop. The bands of the clean pattern (Scan~1) and of the two noisy patterns (Scans~2 and~3) were detected with the Radon-based band detection of PyEBSDIndex~\citep{ref6}, with 180 angular and 90 radial bins, keeping the eight strongest bands of each pattern. A band of the clean pattern counted as matched when a band of the noisy pattern lay within $3^{\circ}$ in $\theta$ and 5~pixels in $\rho$, and a scan point was excluded when either noisy pattern matched fewer than two of the eight clean-pattern bands. In each noisy scan, about one fifth of the scan points share none of the eight bands with the clean pattern (Figure~\ref{fig:bandmatch}c). More than half of the excluded points fail the criterion in both noisy scans, and the excluded points lie mostly along grain boundaries, where patterns from neighboring grains overlap, and are denser in the lower part of the scan (Figure~\ref{fig:bandmatch}d). In total, the filter removed 120\,534 of the 278\,313 scan points (43.3\%), leaving the 157\,779 points described in Section~\ref{sec:setup}.

\section{Downstream orientation accuracy on the EBSD\_Ni scan}
\label{appendix:misorientation_ni}
\setcounter{figure}{0}

\begin{figure}[H]
    \centering
    \includegraphics[width=\textwidth]{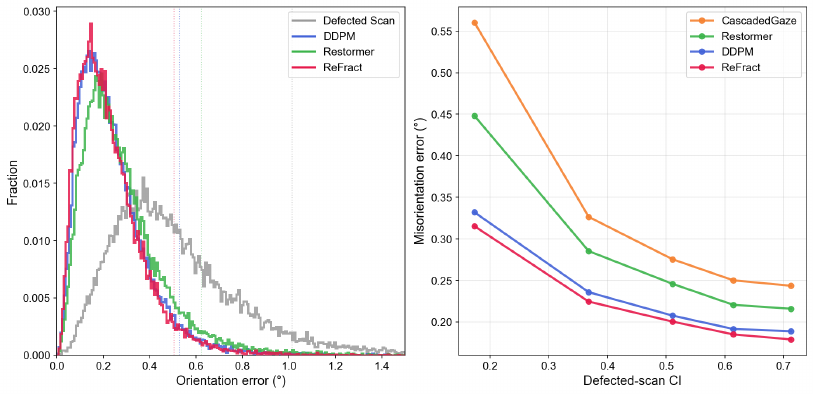}
    \caption{Downstream orientation accuracy on the EBSD\_Ni test scan (Scan~9). (a)~Orientation-error probability density per method, with dotted vertical lines marking each method's 95th-percentile error. (b)~Median misorientation in each bin of the defective-scan confidence index, used as a proxy for input pattern quality.}
    \label{fig:misorientation_ni}
\end{figure}

Figure~\ref{fig:misorientation_ni} repeats, for the EBSD\_Ni test scan, the analysis reported for EBSD\_Ti64ELI in Figure~\ref{fig:misorientation_ti}. Because the defective EBSD\_Ni scan is already indexed reliably (82.4\% ISR, Table~\ref{tab:indexing_comparison}), the differences between restoration methods are smaller than on EBSD\_Ti64ELI. All methods nevertheless collapse the broad error distribution of the defective scan toward a peak near $0.15^{\circ}$, and the stratified view in panel~(b) preserves the same ordering observed on EBSD\_Ti64ELI: ReFract gives the lowest misorientation in every input-quality bin, followed by DDPM, Restormer, and CascadedGaze, with the margin widening on the lowest-CI inputs.

\end{document}